\documentclass[11pt,letterpaper]{article}
\usepackage[margin=1in]{geometry}
\usepackage[T1]{fontenc}
\usepackage{amsmath,amssymb,amsthm,microtype}
\usepackage[hidelinks]{hyperref}
\usepackage[nameinlink]{cleveref}
\crefformat{equation}{\textup{\mbox{(#2#1#3)}}}

\newtheorem{theorem}{Theorem}
\newtheorem{lemma}[theorem]{Lemma}
\newcommand{\E}{\mathbb{E}}
\newcommand{\OPT}{\mathrm{OPT}}
\newcommand{\ALG}{\mathrm{ALG}}

\title{\Large An Optimal Single-Sample Prophet Inequality for XOS Valuations}
\author{%
  Andr\'es Cristi\thanks{\texttt{\{andres.cristi, jiechen.zhang\}@epfl.ch}}
  \qquad Jiechen Zhang\footnotemark[1] \\
  EPFL
}
\date{}
\hypersetup{
  pdftitle={An Optimal Single-Sample Prophet Inequality for XOS Valuations},
  pdfauthor={Andr\'es Cristi, Jiechen Zhang}
}

\begin{document}
\nocite{*}
\maketitle
\vspace{-1.5em}

\begin{abstract}
We study sample-based prophet inequalities for online combinatorial allocations. If the valuation functions are XOS and distributions are known, an online allocation can
always guarantee a $1/2$ fraction of the optimal offline welfare, and this factor is best possible. We show that a single independent sample from each buyer's valuation distribution suffices to obtain
the same guarantee. Our guarantee holds even in a \emph{two-sided game of Googol} setting, meaning that for the analysis we only need that for every single buyer, exchanging the sample with the true value preserves the joint distribution of the instance. Our rule computes a tentative bundle for
each arriving buyer by computing the offline allocation on an instance generated by reshuffling the true valuations of past buyers with their samples. A further resampling procedure removes items from the tentative bundle to ensure that, conditional on the bundle and the buyer's valuation,
each item in the bundle is allocated with probability $1/2$.
\end{abstract}

\section{Introduction}

Let $M$ be a finite set of indivisible items. In the online combinatorial allocation problem, a sequence of $n$ buyers indexed by their arrival order
have valuation functions denoted by $V_i\colon 2^M\to\mathbb{R}_{\geq0}$. On buyer $i$'s arrival,
the rule sees $V_i$ and irrevocably allocates a bundle $A_i$ of remaining
items. Its welfare is $\ALG=\sum_i V_i(A_i)$. We compare this welfare with that of a prophet who knows $V$ and
maximizes welfare over disjoint bundles. We denote the welfare of the prophet by $\OPT$. We assume
$\E[V_i(M)]<\infty$ for every buyer $i$. In the prophet inequality setting, the valuations are drawn independently from known distributions. We study the single-sample variant, in which instead of the distributions, we are only given an independent sample $S_i$ for each buyer. We denote by $V$ the vector of valuation functions and by $S$ the vector of samples. 

An XOS valuation is a maximum of finitely many nonnegative additive
valuations. For the case where all valuations are XOS, and we are given the distributions,
Feldman, Gravin, and Lucier~\cite{FGL} obtained a $1/2$ guarantee using
static item prices, which is tight, as already with a single item no better guarantee is possible. 
With one sample per buyer, D\"utting et al.~\cite{DKLRS}
obtained a guarantee of $1/576$, which Chawla and Dang~\cite{CD} improved
to $1/(6\sqrt{3})$. We show that one sample suffices for the optimal
factor $1/2$.

\begin{theorem}\label{thm:main}
Suppose the valuations are XOS and the joint distribution of $(S,V)$
is invariant under exchanging $S_i$ and $V_i$ for any buyer $i$.
There is an online allocation rule satisfying
$\E[\ALG]\geq \tfrac12\E[\OPT]$.
More generally, given any fixed offline allocation rule $B$ that assigns
disjoint bundles $B_i(v)$ on input $v$, the online rule makes two calls
to $B$ per arrival in expectation and satisfies
\[
  \E[V_i(A_i)\mid V_i]
  \geq \tfrac12\E[V_i(B_i(V))\mid V_i]
  \qquad\text{for each buyer $i$}.
\]
\end{theorem}

Interestingly, our algorithm does not need to know the arrival order in advance, and for the analysis to hold, the order may even depend on the unordered pairs $\{S_i,V_i\}$.\footnote{It should not depend, however, on the decisions of the algorithm or the ordered pairs $(S_i,V_i)$.}
For example, buyers may arrive in decreasing order of
$\max\{S_i(M),V_i(M)\}$, with ties broken by buyer identity.
More generally, we may draw the pairs and the order jointly and then
use independent fair coins to select the samples. This includes the
\emph{two-sided game of Googol}~\cite[Section~2]{DKLRS}, where an
adversary fixes the pairs $\{S_i,V_i\}$ and the arrival order, and then independent coins determine for each pair which is the sample and which is the true value.

\section{The allocation rule}

Assume we are given an offline allocation rule $B$, and denote by $B_i(v)$ the set it allocates to buyer $i$ on profile $v$.
Write $B_{<i}(v)=\bigcup_{h<i}B_h(v)$
and let $S_{>i}$ denote the samples of later buyers. We define the vector $Z_{<i}$,
by choosing one of $S_h$ and $V_h$ uniformly at random, independently for each $h<i$. Upon arrival of buyer $i$, we use the following procedure to choose the set $A_i$.
\begin{enumerate}
\item \textbf{The tentative bundle.}
Draw $Z_{<i}$ and run $B$ using buyer $i$'s actual valuation $V_i$, together with the samples for future buyers.
Let $T_i=B_i(Z_{<i},V_i,S_{>i})$ be the resulting bundle and let $C$
consist of the items in $T_i$ still available.

\item \textbf{The random filter.}
Flip a fair coin until the first head. For each tail, draw a fresh
$Z_{<i}$ and keep in $C$ only the items that $B(Z_{<i},S_i,S_{>i})$
assigns to \emph{earlier} buyers. On the first head, allocate $A_i=C$ to buyer $i$.
Notice that each test of this filter uses $S_i$ instead of $V_i$, as did every call to $B$ before buyer $i$ arrived.
\end{enumerate}

Notice that computing $T_i$ takes one call to $B$, and the filter uses in expectation one call to $B$, which results in the algorithm using in expectation only two calls to $B$ per buyer.
Intuitively, an item in $T_i$ that often goes to earlier buyers is less
likely to be available. The tests of the filter compensate for this across buyers. On one hand, an item that
is rarely available for $i$ will easily pass the tests, so it is unlikely to be filtered out from the tentative bundle. On the other hand, an item that is always available for $i$ only passes the filter if the first coin flip is heads.

\section{Proof of the guarantee}

Fix the unordered pairs $\{S_i,V_i\}$. We can exchange
$S_h$ and $V_h$ for any subset of buyers, so all sample assignments are
equally likely. Given $S_{\geq i}=(S_i,S_{>i})$, $V_i$ is fixed and the
earlier choices remain independent and uniform. Denote the probability that
item $j$ passes one test by
\[
  p_i(j)=\Pr_Z\bigl(j\in B_{<i}(Z_{<i},S_i,S_{>i})\bigr).
\]
Notice that $p_i(j)$ is a random variable, as it depends on $S_{\geq i}$.
\begin{lemma}\label[lemma]{lem:retention}
For every buyer $i$ and item $j$,
\begin{align}
  \Pr(j\text{ is allocated before }i\mid S_{\geq i})
     &=\tfrac12 p_i(j), \label{eq:before}\\
  \Pr(j\in A_i\mid S_{\geq i},T_i)
     &=\tfrac12\mathbf{1}_{\{j\in T_i\}}. \label{eq:retain}
\end{align}
\end{lemma}

\begin{proof}
For the base case $i=1$, both sides of \cref{eq:before} vanish. For \cref{eq:retain}, notice that no item is allocated to earlier buyers, so all items fail the test, and therefore all items in $T_1$ are allocated with probability exactly $1/2$. 

Assume now that both equations hold for buyers $\{1,...,i-1\}$. We can split the probability of allocating $j$ before $i$ into allocating before $i-1$ and at $i-1$. Notice that, conditional on $S_{\geq i}$, all inputs we pass to $B$ before buyer $i$ follow the same distribution as $W=(Z_{<i},S_{\geq i})$, since
$S_h$ and $V_h$ are each uniform on the same pair. Hence
\begin{align*}
  \Pr&(j\text{ is allocated before }i\mid S_{\geq i})\\
   &= \Pr(j\text{ is allocated before }i-1 \mid S_{\geq i}) + \Pr(j\in A_{i-1} \mid S_{\geq i})\\
   &= \E\Big[ \Pr(j\text{ is allocated before }i-1 \mid S_{\geq i-1}) + \Pr(j\in A_{i-1} \mid S_{\geq i-1}) \,\Big|\, S_{\geq i}\Big]\\
   &= \E\Big[ \tfrac12 p_{i-1}(j) + \tfrac12 \mathbf{1}_{\{j\in T_{i-1}\}} \,\Big|\, S_{\geq i}\Big]\\
   &=\frac{1}{2} \left(\Pr_Z(j\in B_{<i-1}(W))+\Pr_Z(j\in B_{i-1}(W)) \right)\\
   &=\frac{1}{2} \Pr_Z(j\in B_{<i}(W))=\tfrac12 p_{i}(j).
\end{align*}
The last equality uses the disjointness of the offline bundles.

To prove \cref{eq:retain}, assume \cref{eq:before} holds
at $i$. If we condition on $S_{\geq i}$, $T_i$ only depends on the
fresh coins that determine $Z_{<i}$, so it is conditionally independent of the event that $j$ is available when $i$ arrives. Thus, conditional on $S_{\geq i}$ and $T_i$, item $j$ is available with probability  $1-p_i(j)/2$. Take $j\in T_i$. Recall that $p_i(j)$ is the probability that $j$ passes one test, conditional on $S_{\geq i}$. To simplify notation, take $p=p_i(j)$. For $j$ to pass the filter, every time the coin lands tails, it must pass a test. Thus, the probability that $j$ is available and passes the filter is
\[
  (1-p/2)\sum_{\ell\geq 0} (p/2)^\ell \cdot (1/2) = (1/2)(1-p/2)\cdot \frac{1}{1-p/2} = 1/2.
\]
For $j\notin T_i$, both sides of \cref{eq:retain} are zero, so this concludes the proof.
\end{proof}

Notice that the probability of passing the filter exactly balances with the probability of being available. This is similar to typical algorithms for online contention resolution schemes. For example, Ezra et al.~\cite[Algorithm~2]{EFGT} use the same
acceptance probability $1/(2-p)$ for matching with vertex arrivals. The difference here is that we generate this acceptance probability using the samples instead of computing the probability of being available and tossing a coin.

\begin{proof}[Proof of \Cref{thm:main}]
Given $S_{\geq i}$ and $T_i$, choose additive weights $a_j$ such that
$V_i(C)\geq\sum_{j\in C}a_j$ for all $C\subseteq T_i$, with equality
at $T_i$. Such weights exist since $V_i$ is XOS. \Cref{lem:retention} gives
\[
  \E[V_i(A_i)\mid S_{\geq i},T_i]
     \geq\sum_{j\in T_i}a_j\Pr(j\in A_i\mid S_{\geq i},T_i)
     =\tfrac12 V_i(T_i).
\]
Given $V_i$, the entries of $Z_{<i}$ and $S_{>i}$ are independent uniform
draws from their respective pairs. Thus $T_i$ and $B_i(V)$ have the
same conditional distribution. This proves the inequality for each buyer
with the pairs and order fixed. Returning to the original buyer labels,
we average over the pairs and order conditional on $V_i$. Taking expectations
and summing over buyers gives the welfare guarantee when $B$ maximizes
welfare with fixed tie-breaking.
\end{proof}

\section{Further Implications}

\paragraph{Approximate offline rules.}
If $B$ earns a fraction $\rho$ of optimal welfare, the online rule earns
at least $\rho/2$. For randomized $B$, use one seed for all calls and
average over the seed.

\paragraph{A bound on the number of calls.}
To use at most $r\geq1$ calls per buyer, we can simply allocate $\emptyset$ if we reach the $r$th tail
in the filter. The following coupling argument shows this only comes at an exponentially small loss. Couple both rules using the same tentative
bundles, flips and tests. Whenever the truncated rule allocates an item,
the original rule allocates it in the same round or earlier. Thus for
$j\in T_i$ and $p=p_i(j)$, the truncated rule satisfies
\[
  \Pr(j\in A_i\mid S_{\geq i},T_i)
     \geq (1-p/2)\sum_{k=0}^{r-1}(p/2)^k/2
     =\tfrac12\bigl(1-(p/2)^r\bigr)\geq\tfrac12(1-2^{-r}).
\]
The additive weights in the proof give the same factor for welfare.

\paragraph{Divisible items.}
The proof also applies to capped-XOS valuations~\cite{CD}, which are
maxima of functions $\sum_j a_j\min\{x_j,c_j\}$ for quantities
$x_j\in[0,1]$, nonnegative weights $a_j$ and caps $c_j\in[0,1]$.
Represent each unit as $[0,1)$ and lay out the offline shares as
disjoint intervals in a fixed buyer order. The finitely many profiles
from the fixed pairs induce a finite partition by interval endpoints.
\Cref{lem:retention} applies to each piece, so conditional on the
tentative bundle, the allocated quantities $y_j\leq x_j$ have means
$x_j/2$. For a clause attaining the value at $x$ and $x_j>0$,
$\min\{y_j,c_j\}\geq(y_j/x_j)\min\{x_j,c_j\}$. Taking expectations
gives the same half guarantee.

\section{Further Related Work}

\paragraph{Online combinatorial auctions with known distributions.}
For XOS buyers, Feldman, Gravin, and Lucier~\cite[Lemma~3.4]{FGL}
use the same additive weights as in the proof of \Cref{thm:main}
to set prices. They give each item the weight it receives in the
offline allocation, or zero if unallocated, and post half its expected
weight as its price. Each buyer then chooses a utility-maximizing bundle
of the remaining items. D\"utting et al.~\cite{DFKL} recover this
guarantee through their general framework of balanced prices.

For the larger class of subadditive valuations, D\"utting, Kesselheim,
and Lucier~\cite{DKL} obtain an $O(\log\log |M|)$ approximation with
static item prices. Cai et al.~\cite{CGJLMVWZ} improve this bound to
$O(\log\log\log |M|)$ and show that static anonymous item prices
cannot guarantee a constant fraction of the expected offline optimum,
even with randomized prices and only two buyers.
Correa and Cristi~\cite{CC} give an online allocation
rule with a $1/6$ guarantee. MacRury et al.~\cite{MNPSSS} obtain this
factor up to an arbitrarily small loss in expected polynomial time,
and Kroll et al.~\cite{KMRS} improve the guarantee to $1/4$.
The XOS guarantee of $1/2$ cannot extend to all subadditive valuations,
even with only four buyers~\cite{CZ}.

\paragraph{Single-sample prophet inequalities.}
Azar, Kleinberg, and Weinberg~\cite{AKW} derived single-sample prophet
inequalities from order-oblivious secretary algorithms. For one item,
Rubinstein, Wang, and Weinberg~\cite{RWW} obtained the optimal factor
$1/2$ using the largest sample as a threshold. For matroids in fixed
order, Abdi et al.~\cite{ABHM} match the distribution obtained by
independently retaining each element of an optimum on a fresh draw
with probability $1/2$. For XOS valuations, \Cref{lem:retention}
allows the retention decisions within a bundle to be correlated.

\paragraph{The arrival order.}
Correa et al.~\cite{CCES} introduced the two-sided game of Googol for
single-item selection in random order. For bipartite matching with
one-sided vertex arrivals, the unit-demand case of our problem,
Kaplan, Naori, and Raz~\cite{KNR} obtain a factor of $3-2\sqrt{2}$
even if the adversary chooses the order after seeing the coin flips
that determine the samples. Our guarantee requires the order to be
fixed before those flips.

\paragraph{Tentative bundles.}
Chawla et al.~\cite[Theorem~15]{CDHW} draw tentative bundles for XOS
buyers from a given ex ante solution. With one copy per item, they
recover at least half its value by running a prophet algorithm for
each item. For subadditive buyers, Chawla and Dang~\cite{CDSub} obtain
a one-sample guarantee of $\rho/120$ from an offline rule that earns
at least a fraction $\rho$ of the optimum. In an intermediate step, they draw one
of two samples for each other buyer to compute the current buyer's
bundle. We resample only past buyers, pairing each sample with the
buyer's actual valuation.

\paragraph{Truthful auctions.}
For XOS buyers and fixed $\varepsilon>0$, D\"utting et al.~\cite{DKLRS}
obtain a truthful $1/2-\varepsilon$ guarantee with polynomially many
samples per buyer. For a known arrival order, Rubinstein and
Singla~\cite{RS} achieve the same guarantee with $O(\log\log |M|)$
samples per buyer and an $\Omega(1/\log\log |M|)$ guarantee with one
sample. Our rule assumes that buyers' valuations are observable.

\section*{Use of AI}

While developing the results in this note, we worked interactively with
OpenAI's Astra~Extra~High. The model proposed an initial solution to the
problem. We verified the argument by hand, simplified the proof, and
wrote most of the manuscript. To make the main idea easier to follow,
we explained the intuition behind the random filter. AI also helped
with proofreading. We take full responsibility for the contents of this
paper.

\bibliographystyle{unsrt}
\begingroup
\small
\let\standardbibliography\thebibliography
\renewcommand{\thebibliography}[1]{%
  \standardbibliography{#1}%
  \setlength{\itemsep}{0pt}%
  \renewcommand{\newblock}{}%
  \let~\space%
}
\bibliography{ref}

@misc{ABHM,
  author        = {Hamed Abdi and Kiarash Banihashem and MohammadTaghi Hajiaghayi and Danny Mittal},
  title         = {On the strong matroid secretary conjecture and beyond},
  howpublished  = {\href{https://arxiv.org/abs/2609.19118}{arXiv:2609.19118}},
  archivePrefix = {arXiv},
  eprint        = {2609.19118},
  year          = {2026}
}

@misc{AKW,
  author        = {Pablo D. Azar and Robert Kleinberg and S. Matthew Weinberg},
  title         = {Prophet inequalities with limited information},
  howpublished  = {\href{https://arxiv.org/abs/1307.3736}{arXiv:1307.3736}},
  archivePrefix = {arXiv},
  eprint        = {1307.3736},
  year          = {2013}
}

@misc{CGJLMVWZ,
  author        = {Yang Cai and Vineet Gupta and Yanchen Jiang and Christopher Liaw and Aranyak Mehta and Grigoris Velegkas and Di Wang and Mingfei Zhao},
  title         = {Nearly tight {$O(\log\log\log m)$} prophet inequalities for subadditive combinatorial auctions},
  howpublished  = {\href{https://www.alphaxiv.org/abs/2612.prophet-inequalities-subadditive-auctions}{Preprint}},
  url           = {https://www.alphaxiv.org/abs/2612.prophet-inequalities-subadditive-auctions},
  year          = {2026}
}

@misc{CD,
  author        = {Shuchi Chawla and Trung Dang},
  title         = {Single-sample prophet inequalities: A combinatorial to single-item reduction},
  howpublished  = {\href{https://arxiv.org/abs/2610.03660}{arXiv:2610.03660}},
  archivePrefix = {arXiv},
  eprint        = {2610.03660},
  year          = {2026}
}

@misc{CDSub,
  author        = {Shuchi Chawla and Trung Dang},
  title         = {A constant-factor single-sample prophet inequality for subadditive valuations},
  howpublished  = {\href{https://arxiv.org/abs/2611.31685}{arXiv:2611.31685}},
  archivePrefix = {arXiv},
  eprint        = {2611.31685},
  year          = {2026}
}

@misc{CDHW,
  author        = {Shuchi Chawla and Trung Dang and Zhiyi Huang and Yifan Wang},
  title         = {Multi-unit combinatorial prophet inequalities},
  howpublished  = {\href{https://arxiv.org/abs/2505.16054}{arXiv:2505.16054}},
  archivePrefix = {arXiv},
  eprint        = {2505.16054},
  year          = {2025}
}

@misc{CCES,
  author        = {Jos{\'e} Correa and Andr{\'e}s Cristi and Boris Epstein and Jos{\'e} A. Soto},
  title         = {The two-sided game of {Googol} and sample-based prophet inequalities},
  howpublished  = {\href{https://arxiv.org/abs/1907.06001}{arXiv:1907.06001}},
  archivePrefix = {arXiv},
  eprint        = {1907.06001},
  year          = {2019}
}

@inproceedings{CC,
  author        = {Jos{\'e} Correa and Andr{\'e}s Cristi},
  title         = {A constant factor prophet inequality for online combinatorial auctions},
  booktitle     = {ACM Symposium on Theory of Computing},
  pages         = {\href{https://doi.org/10.1145/3564246.3585151}{686--697}},
  doi           = {10.1145/3564246.3585151},
  year          = {2023}
}

@misc{CZ,
  author        = {Andr{\'e}s Cristi and Jiechen Zhang},
  title         = {The optimal competitive ratio for subadditive online combinatorial auctions is less than {$1/2$}},
  howpublished  = {\href{https://arxiv.org/abs/2611.24920}{arXiv:2611.24920}},
  archivePrefix = {arXiv},
  eprint        = {2611.24920},
  year          = {2026}
}

@misc{DFKL,
  author        = {Paul D{\"u}tting and Michal Feldman and Thomas Kesselheim and Brendan Lucier},
  title         = {Prophet inequalities made easy: Stochastic optimization by pricing non-stochastic inputs},
  howpublished  = {\href{https://arxiv.org/abs/1612.03161}{arXiv:1612.03161}},
  archivePrefix = {arXiv},
  eprint        = {1612.03161},
  year          = {2016}
}

@misc{DKL,
  author        = {Paul D{\"u}tting and Thomas Kesselheim and Brendan Lucier},
  title         = {An {$O(\log\log m)$} prophet inequality for subadditive combinatorial auctions},
  howpublished  = {\href{https://arxiv.org/abs/2004.09784}{arXiv:2004.09784}},
  archivePrefix = {arXiv},
  eprint        = {2004.09784},
  year          = {2020}
}

@misc{DKLRS,
  author        = {Paul D{\"u}tting and Thomas Kesselheim and Brendan Lucier and Rebecca Reiffenh{\"a}user and Sahil Singla},
  title         = {Online combinatorial allocations and auctions with few samples},
  howpublished  = {\href{https://arxiv.org/abs/2409.11091}{arXiv:2409.11091}},
  archivePrefix = {arXiv},
  eprint        = {2409.11091},
  year          = {2024}
}

@misc{EFGT,
  author        = {Tomer Ezra and Michal Feldman and Nick Gravin and Zhihao Gavin Tang},
  title         = {Online stochastic max-weight matching: Prophet inequality for vertex and edge arrival models},
  howpublished  = {\href{https://arxiv.org/abs/2002.09807}{arXiv:2002.09807}},
  archivePrefix = {arXiv},
  eprint        = {2002.09807},
  year          = {2020}
}

@inproceedings{FGL,
  author        = {Michal Feldman and Nick Gravin and Brendan Lucier},
  title         = {Combinatorial auctions via posted prices},
  booktitle     = {ACM-SIAM Symposium on Discrete Algorithms},
  pages         = {123--135},
  year          = {2015}
}

@misc{KNR,
  author        = {Haim Kaplan and David Naori and Danny Raz},
  title         = {Online weighted matching with a sample},
  howpublished  = {\href{https://arxiv.org/abs/2104.05771}{arXiv:2104.05771}},
  archivePrefix = {arXiv},
  eprint        = {2104.05771},
  year          = {2021}
}

@misc{KMRS,
  author        = {Twan Kroll and Calum MacRury and Rebecca Reiffenh{\"a}user and Siddharth M. Sundaram},
  title         = {An efficient {$1/4$}-competitive prophet inequality for subadditive combinatorial allocations},
  howpublished  = {\href{https://arxiv.org/abs/2612.11643}{arXiv:2612.11643}},
  archivePrefix = {arXiv},
  eprint        = {2612.11643},
  year          = {2026}
}

@misc{MNPSSS,
  author        = {Calum MacRury and Rian Neogi and Kanstantsin Pashkovich and Sahil Singla and Siddharth M. Sundaram and Chaitanya Swamy},
  title         = {Efficient algorithms for online subadditive combinatorial allocations},
  howpublished  = {\href{https://arxiv.org/abs/2610.09050}{arXiv:2610.09050}},
  archivePrefix = {arXiv},
  eprint        = {2610.09050},
  year          = {2026}
}

@misc{RS,
  author        = {Aviad Rubinstein and Sahil Singla},
  title         = {Improved combinatorial auctions with and without samples},
  howpublished  = {\href{https://arxiv.org/abs/2610.17517}{arXiv:2610.17517}},
  archivePrefix = {arXiv},
  eprint        = {2610.17517},
  year          = {2026}
}

@inproceedings{RWW,
  author        = {Aviad Rubinstein and Jack Z. Wang and S. Matthew Weinberg},
  title         = {Optimal single-choice prophet inequalities from samples},
  booktitle     = {Innovations in Theoretical Computer Science Conference},
  pages         = {\href{https://doi.org/10.4230/LIPIcs.ITCS.2020.60}{60:1--60:10}},
  doi           = {10.4230/LIPIcs.ITCS.2020.60},
  year          = {2020}
}
\endgroup
\end{document}